\documentclass[final,5p,times,twocolumn]{elsarticle}
\usepackage{amsmath,amssymb,booktabs,graphicx,microtype,float}
\usepackage{tikz}
\usetikzlibrary{arrows.meta,decorations.pathmorphing}
\usepackage{epstopdf}
\usepackage{placeins}
\usepackage{balance}
\usepackage[colorlinks=true,linkcolor=black,citecolor=blue,urlcolor=blue]{hyperref}
\biboptions{sort&compress}
\graphicspath{{figures/}}

\journal{Nuclear Instruments and Methods in Physics Research Section B: Beam Interactions with Materials and Atoms}
\makeatletter
\def\ps@pprintTitle{%
  \let\@oddhead\@empty
  \let\@evenhead\@empty
  \def\@oddfoot{\hfil\thepage\hfil}
  \let\@evenfoot\@oddfoot
}
\makeatother
\begin{document}
\raggedbottom
\begin{frontmatter}
\title{A Semi-Empirical Model for Ion-Induced Sputtering and Erosion}
\author[1]{J. Song\corref{cor1}}
\ead{songj@frib.msu.edu}
\cortext[cor1]{Corresponding author.}
\author[1]{Y. Choi}
\author[1]{W. Hartung}
\author[1]{S. Kim}
\author[1]{T. Xu}
\affiliation[1]{organization={Facility for Rare Isotope Beams, Michigan State University},city={East Lansing},state={Michigan},country={USA}}
\begin{abstract}
  Recent observations of beam-induced material loss in accelerator components at the Facility for Rare Isotope Beams (FRIB),
  with increasing accumulated beam time, require reliable predictions of material erosion rates and component lifetimes
  to prevent potential operational failures, such as cooling water leaks and vacuum leaks.
  A semi-empirical computational model incorporating both nuclear and electronic sputtering contributions has been developed.
  The model calculates nuclear and electronic stopping powers based on projectile species, energy, charge state,
  and target properties, and subsequently predicts total sputtering yields as a function of the incidence angle.
  Comparisons with published experimental sputtering yields in both low- and intermediate-energy regimes show
  mean absolute relative deviations of less than 30$\%$.
  The model is implemented in a standalone computational tool, \texttt{IonSputter.html},
  providing a practical means of estimating ion-induced sputtering yields and material erosion depths
  in accelerator components.
\end{abstract}
\end{frontmatter}

\section{Introduction}
Energetic heavy-ion beams can induce significant surface erosion in accelerator components through sputtering,
potentially reducing component lifetimes and compromising structural integrity \cite{Trachanas}.
Beam-induced surface interactions have also been recognized as a major operational concern at several accelerator
facilities, including CERN, GSI, and BNL \cite{Mahner2008}.
In severe cases, progressive material erosion may compromise the structural integrity of accelerator components,
potentially leading to cooling-water leaks, vacuum leaks, or both, and consequently resulting in unplanned accelerator
downtime. At FRIB, beam-induced material loss has recently been observed, motivating the development of
a computational model to predict sputtering yields and material erosion rates and ultimately assess component lifetimes.

\begin{figure}[!t]
\centering
\resizebox{\columnwidth}{!}{%
  
\begin{tikzpicture}[
  x=.54cm,y=.54cm,>=stealth,font=\small,
  atom/.style={draw=black!75,fill=white,line width=.5pt},
  heated/.style={atom,fill=black!45},
  recoil/.style={->,line width=.8pt},
  trajectory/.style={->,dashed,line width=.65pt},
  transfer/.style={->,decorate,decoration={snake,amplitude=.8pt,
    segment length=3.5pt,post length=2pt},line width=.6pt}
]
  \begin{scope}[active/.style={draw=black,fill=black!20,line width=.6pt},
      patharrow/.style={->,line width=.8pt},
      trajectory/.style={->,dashed,line width=.8pt}]
    \node[anchor=west,font=\bfseries] at (-.35,2.15) {(a)};
    \draw[fill=black!4,draw=none]
    (-.30,-2.45) rectangle (7.2,0);
    \draw[line width=.65pt]
    (-.30,0)--(7.2,0);
    \foreach \i in {0,...,6}{
      \foreach \j in {0,...,3}{
        \draw[atom]
        (\i,-.30-.65*\j) circle (.13);
      }
    }
    
    \fill (2.58,1.05) circle (.12);
    \draw[patharrow]
    (2.60,.96)--(2.92,0.01);
    \draw[trajectory]
    (2.92,0)
    --(3.10,-.33)
    --(3.84,-.86)
    --(3.55,-2.15);
    \draw[patharrow]
    (2.89,-.32)
    --(2.18,-.9);
    \draw[trajectory]
    (2.18,-.83)
    --(1.45,-2.3);
    \draw[patharrow]
    (1.93,-.83)
    --(.85,.75);
    \draw[patharrow]
    (4.09,-.92)
    --(4.94,-.5);
    \draw[trajectory]
    (4.94,-.50)
    --(6.65,-0.60);
    \draw[patharrow]
    (5.14,-.08)
    --(5.28,.75);
    \draw[active] (2.9,-.33) circle (.13);
    \draw[active] (1.9,-.92) circle (.13);
    \draw[active] (4.1,-.93) circle (.13);
    \draw[active] (5.1,-.22) circle (.13);
    \node[anchor=south] at (2.65,1.20)
         {Incident ion};
         
         \node[anchor=south east] at (7.5,.06)
              {Surface};
              
              \node[anchor=north] at (2.55,-2.50)
                   {Target material};
                   
  \end{scope}
  \begin{scope}[xshift=4.2cm]
    \node[anchor=west,font=\bfseries] at (-.35,2.15) {(b)};
    \fill[black!4] (-.35,-3.55) rectangle (6.35,0);
    \begin{scope}
      \clip (-.35,-3.55) rectangle (6.35,0);
      \fill[black!9] (3,-1.35) ellipse (2.05 and 2.4);
      \fill[black!15] (3,-1.35) ellipse (1.45 and 1.95);
      \fill[black!22] (3,-1.35) ellipse (.85 and 1.55);
    \end{scope}
    \foreach \i in {0,...,6}{
      \foreach \j in {0,...,4}{
        \ifnum\j=0
        \ifnum\i=2\else\ifnum\i=4\else
	\draw[atom] (\i,-.35) circle (.16);
        \fi\fi
        \else
        \draw[atom] (\i,-.35-.75*\j) circle (.16);
        \fi
      }
    }
    \draw[line width=.65pt] (-.35,0)--(6.35,0);
    \fill (2.65,1.55) circle (.13);
    \node[anchor=west] at (1.5,2) {Incident ion};
    \draw[recoil] (2.68,1.4)--(2.95,0);
    \draw[trajectory] (2.95,0)--(3.5,-3.35);
    \foreach \p in {(3,-.35),(3,-1.10),(3,-1.85),(3,-2.60),
      (2,-1.10),(4,-1.10),(2,-1.85),(4,-1.85)}{
      \draw[heated] \p circle (.16);
    }
    \foreach \p in {(2.65,-.70),(3.43,-.72),(2.65,-1.45),(3.55,-2.15)}{
      \fill \p circle (.065);
    }
    \draw[transfer] (2.65,-.70)--(2.12,-1.00);
    \draw[transfer] (3.43,-.72)--(3.86,-1.00);
    \draw[transfer] (2.65,-1.45)--(2.13,-1.76);
    \draw[transfer] (3.55,-2.15)--(3.90,-1.98);
    \draw[recoil] (2,-.35)--(1.35,1.03);
    \draw[recoil] (4,-.35)--(4.75,1.03);
    \draw[heated] (1.28,1.22) circle (.16);
    \draw[heated] (4.82,1.22) circle (.16);
    \node[anchor=south east] at (6.85,.05) {Surface};
    \node[font=\small] at (3,-3.95) {Electron--phonon coupling};
  \end{scope}
  \draw[atom] (.2,-4.65) circle (.16);
  \node[anchor=west] at (.45,-4.65) {Target atom};
  \fill (4.45,-4.65) circle (.065);
  \node[anchor=west] at (4.7,-4.65) {Excited electron};
  \draw[heated] (10,-4.65) circle (.16);
  \node[anchor=west] at (10.25,-4.65) {Heated atom};
\end{tikzpicture}%
}
\caption{Schematic illustration of (a) nuclear sputtering through successive atomic collisions, adapted from Ref.~\cite{Sigmund},
  and (b) electronic thermal-spike sputtering through electronic excitation, electron--phonon coupling,
  localized lattice heating, and surface atom emission, based on Ref.~\cite{Mieskes}.}
\label{fig:sputtering-mechanisms}
\end{figure}
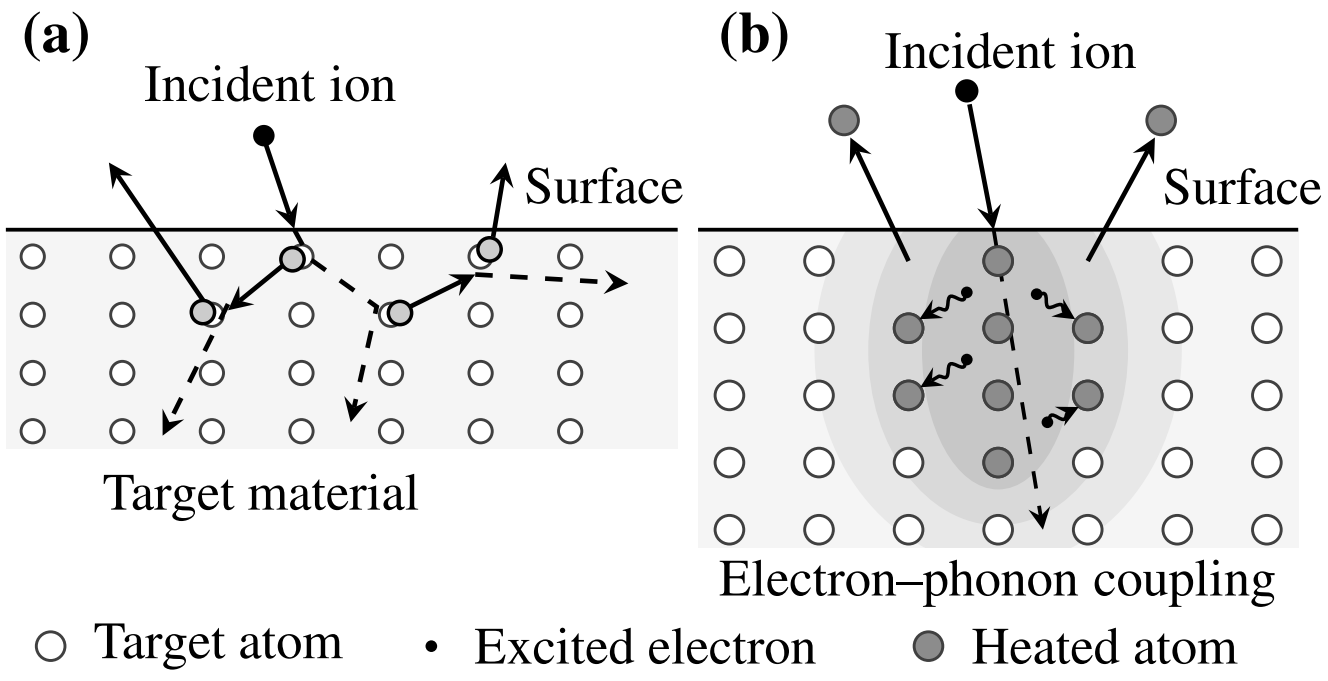

\begin{figure}[!t]
\centering
\resizebox{\columnwidth}{!}{%
\begin{tikzpicture}[
  box/.style={draw,rounded corners=2mm,align=center,minimum height=10mm,
              inner sep=4pt,font=\large,line width=.6pt,fill=white},
  group/.style={draw,dashed,rounded corners=3mm,line width=.55pt},
  flow/.style={->,>=stealth,line width=.65pt},
  coupling/.style={<->,>=stealth,dashed,line width=.65pt}
]
\node[box,minimum width=35mm] (ion) at (0,0) {Incident ion};
\draw[group] (-7.05,-.9) rectangle (-.7,-6.05);
\draw[group] ( .7,-.9) rectangle (7.05,-6.05);
\node[box,minimum width=51mm] (sn) at (-3.875,-1.6)
  {Nuclear stopping ($S_n$)};
\node[box,minimum width=51mm] (se) at (3.875,-1.6)
  {Electronic stopping ($S_e$)};
\node[box,text width=25mm] (recoil) at (-5.45,-3.3)
  {Atomic recoils};
\node[box,text width=25mm] (nts) at (-2.3,-3.3)
  {Nuclear heating\\$Y_{\rm NTS}$};
\node[box,text width=36mm] (ets) at (3.875,-3.3)
  {Electronic heating\\$Y_{\rm ETS}$};
\node[box,text width=25mm,minimum height=15mm] (yn) at (-5.45,-5.15)
  {Nuclear\\sputtering\\$Y_n$};
\node[box,text width=46mm,minimum height=15mm] (ts) at (3.875,-5.15)
  {Thermal-spike sputtering \\$Y_{\rm TS}=Y_{\rm NTS}+Y_{\rm ETS}$};
\node[box,minimum width=47mm,minimum height=13mm] (tot) at (0,-7.55)
  {Total sputtering yield\\$Y_{\rm tot}=Y_n+Y_{\rm TS}$};
\draw[flow] (ion.south west) -- (sn.north);
\draw[flow] (ion.south east) -- (se.north);
\draw[flow] (sn.south) -- (recoil.north);
\draw[flow] (sn.south) -- (nts.north);
\draw[flow] (se.south) -- (ets.north);
\draw[flow] (recoil.south) -- (yn.north);
\draw[flow] (nts.south) -- (ts.west);
\draw[flow] (ets.south) -- (ts.north);
\draw[coupling] (nts.east) -- (ets.west);
\draw[line width=.65pt] (yn.south) -- (-5.45,-6.65) -- (3.875,-6.65) -- (ts.south);
\draw[flow] (0,-6.65) -- (tot.north);
\end{tikzpicture}}
\caption{Schematic of the yield decomposition adopted in this work, based on the nuclear sputtering
  and thermal-spike concepts discussed in Refs.~\cite{Sigmund,Mieskes}. The dashed arrow indicates possible
  coupling between nuclear and electronic heating; coupled transport is not explicitly solved
  by the empirical model.}
\label{fig:mechanisms}
\end{figure}
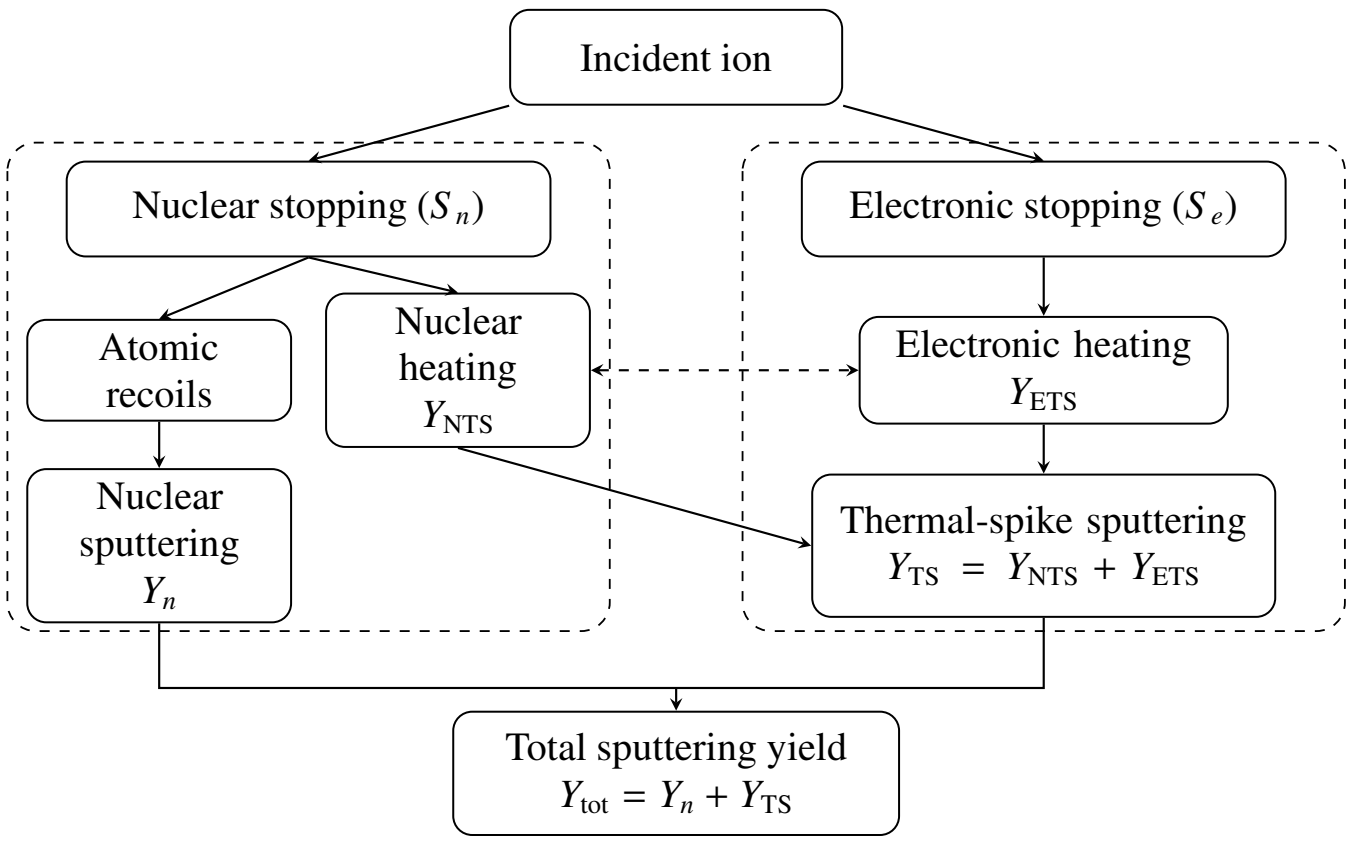

Sputtering may play a significant role in the observed material erosion and involves the ejection of surface atoms
from the target material under energetic ion bombardment.
In the present work, sputtering is described
in terms of two contributions: nuclear sputtering and thermal-spike sputtering.
Nuclear sputtering ($Y_n$) arises from momentum transfer to target nuclei through elastic collisions.
As illustrated in Fig.~\ref{fig:sputtering-mechanisms}(a), successive atomic recoils can eject a near-surface
atom when its outward kinetic energy is sufficient to overcome the surface binding energy
$U_s$ \cite{Sigmund,Yamamura}.
Thermal-spike sputtering is associated with transient, localized heating induced by energy deposition.
In the electronic thermal-spike mechanism, energy initially deposited in the electronic subsystem
is transferred to the lattice through electron--phonon coupling. The resulting local lattice heating may lead
to surface atom emission, as shown in Fig.~\ref{fig:sputtering-mechanisms}(b).
Localized lattice heating can also arise from energy deposited directly into the atomic subsystem through nuclear collisions,
giving rise to nuclear thermal-spike sputtering  \cite{Mieskes}.
The yield decomposition adopted in this work is illustrated in Fig.~\ref{fig:mechanisms}.
The total sputtering yield is expressed as
\begin{align}
  Y_{\rm tot}&=Y_n+Y_{\rm TS},\\
  Y_{\rm TS}&=Y_{\rm NTS}+Y_{\rm ETS}.
\end{align}
Here $Y_n$ is the nuclear sputtering yield and $Y_{\rm TS}$ is the additional thermal-spike sputtering yield. The terms $Y_{\rm NTS}$ and $Y_{\rm ETS}$ represent empirical contributions associated with nuclear and electronic stopping, respectively. All yields are expressed in atoms per incident ion. This decomposition provides a semi-empirical representation of the contributions
associated with nuclear and electronic energy deposition.

Conventional simulation codes such as SRIM/TRIM \cite{SRIM2010} and SDTrimSP \cite{Szabo} calculate nuclear sputtering yields
based on the binary collision approximation but do not explicitly account for nuclear or electronic thermal-spike sputtering.
The thermal-spike model developed by Mieskes et al. \cite{Mieskes} accounts for both nuclear and electronic thermal-spike
contributions but does not calculate nuclear sputtering yields and requires externally calculated quantities
such as nuclear and electronic stopping powers.

In this work, a unified semi-empirical model is developed to calculate nuclear and electronic stopping powers,
nuclear and thermal-spike sputtering yields, and material erosion depths within a single computational framework.
The model accounts for projectile energy, charge state, target material properties, and incidence angle
without requiring external simulation codes.
This integrated approach facilitates the evaluation of beam-induced material erosion and its potential impact
on accelerator component lifetimes.
All incidence angles $\theta$ are measured from the surface normal.

\section{Stopping power}
\subsection{Nuclear stopping}
The nuclear stopping power is calculated using the Ziegler–Biersack–Littmark (ZBL) universal stopping formalism
\cite{SRIM2010,ZBL} , in which the reduced energy is defined as
\begin{equation}
\epsilon=\frac{32.53 M_t E_{\rm keV}}{Z_p Z_t(M_p+M_t)(Z_p^{0.23}+Z_t^{0.23})},
\end{equation}
where $Z$ and $M$ denote the atomic number and atomic mass (in u), respectively,
and the subscripts p and t refer to the projectile and target. The incident ion energy is expressed in keV.
\begin{equation}
s_n(\epsilon)=\begin{cases}
\displaystyle\frac{\ln(1+1.1383\epsilon)}{2(\epsilon+0.01321\epsilon^{0.21226}+0.19593\sqrt{\epsilon})},&\epsilon\leq30,\\[6pt]
\displaystyle\frac{\ln\epsilon}{2\epsilon},&\epsilon>30.
\end{cases}
\end{equation}
The stopping cross section in eV cm$^2$/atom and stopping power in keV/nm are
\begin{align}
\sigma_n&=\frac{8.462\times10^{-15} Z_pZ_tM_p}{(M_p+M_t)(Z_p^{0.23}+Z_t^{0.23})}s_n(\epsilon),\\
S_n&=10^{-10}n\sigma_n,\qquad n=\frac{\rho N_A}{M_t}.
\end{align}
Here $\rho$ is in g/cm$^3$ and $n$ in atoms/cm$^3$.

\subsection{Electronic stopping}
Electronic stopping is calculated using a semi-empirical Ziegler-based model~\cite{ZBL}
adapted from CATIMA/SRIM85 \cite{CATIMA}. Outside its supported range of projectile species, target materials,
and energies, a simplified relativistic Bethe--Bloch formalism~\cite{Bethe} is employed.
In the Ziegler-based model, the electronic stopping cross section is expressed as
\begin{equation}
\sigma_e = Z_{\rm eff}^{2}\sigma_p,
\end{equation}
where $\sigma_p$ is the electronic stopping cross section for a proton at the same velocity.
The proton stopping cross section is evaluated using the semi-empirical expression
\begin{equation}
\sigma_p = \frac{\sigma_L\sigma_H}
                 {\sigma_L+\sigma_H},
\end{equation}
where $\sigma_L$ and $\sigma_H$ represent the low- and high-velocity parameterizations,
respectively. The effective charge $Z_{\rm eff}$ accounts for the projectile velocity and electronic
screening in the target material. 
The corresponding electronic stopping power is
\begin{equation}
S_e^{\rm Z} = 10^{-10}n\sigma_e,
\end{equation}
where $\sigma_e$ is in eV\,cm$^2$/atom, $n$ is in atoms/cm$^3$, and $S_e^{\rm Z}$ is in keV/nm.
In the simplified relativistic Bethe--Bloch formalism,
the electronic stopping power is expressed as
\begin{equation}
S_e^{\rm BB} =
10^{-4}K\rho\frac{Z_t}{M_t}
\frac{Z_{\rm eff}^{2}}{\beta^{2}}L,
\end{equation}
where $K=0.307075$ MeV\,cm$^2$/g.
The stopping number $L$ is given by
\begin{equation}
L=\ln\left(
\frac{2m_ec^2\beta^2\gamma^2}{I}
\right)-\beta^2,
\end{equation}
where $I$ is the mean excitation energy of the target.
The relativistic parameters are defined as
\begin{equation}
\gamma=1+\frac{E_u}{m_uc^2},
\qquad
\beta=\sqrt{1-\dfrac{1}{\gamma^{2}}},
\end{equation}
where $m_uc^2=931.494$ MeV and $E_u$ denotes the kinetic energy per nucleon, using the approximation of one
atomic mass unit per nucleon.
For equilibrium charge states in the Bethe--Bloch approximation, the effective
charge is estimated using the semi-empirical Barkas formula~\cite{Barkas}:

\begin{equation}
Z_{\rm eff}=Z_p
\left[1-\exp\left(-125\beta Z_p^{-2/3}\right)\right].
\end{equation}

The implemented Ziegler-based parameterization is restricted to Au and I projectiles incident on Ti, Zr, and Au targets
at energies below 10 MeV/u and above its reduced-velocity cutoff. Outside this range, or when the parameterization
does not return a positive finite stopping power, the simplified Bethe--Bloch approximation is employed.
For a specified incident charge state $q$, the ionization fraction in the Ziegler-based screening model is replaced
by $q/Z_p$, while $Z_{\rm eff}=q$ is used in the Bethe--Bloch approximation. This approach allows the
model to account approximately for both equilibrium and specified incident charge states. Electronic stopping
powers obtained from external calculations can also be supplied directly, extending the applicability of the
computational tool. The Bethe--Bloch approximation requires positive stopping numbers and effective charges.

\section{Sputtering models}
\subsection{Nuclear sputtering}

The nuclear sputtering contribution $Y_n$, illustrated in Fig.~\ref{fig:sputtering-mechanisms}(a), is calculated using
a modified form of the empirical expression proposed by Yamamura and Tawara \cite{Yamamura}, based on Sigmund's
sputtering theory \cite{Sigmund}. The sputtering yield at normal incidence is given by
\begin{equation}
Y_0=0.042\frac{Q\alpha^*}{U_s}
\frac{\sigma_n}{1+\Gamma k_e\epsilon_Y^{0.3}}
\left(1-\sqrt{\frac{E_{\rm th}}{E}}\right)^s,
\end{equation}
where $\sigma_n$ is the nuclear stopping cross section obtained from Eq.~(5) and converted from eV\,cm$^2$/atom
to eV\,\AA$^2$/atom, $U_s$ is the surface binding energy in eV, and $E_{\rm th}$ is the threshold energy for
sputtering. The numerical coefficient 0.042 is in units of \AA$^{-2}$.
In the implementation, $r=M_t/M_p$, $D=Z_p^{2/3}+Z_t^{2/3}$, and
\begin{align}
\alpha^* &=
\begin{cases}
0.249r^{0.56}+0.0035r^{1.5}, & r\geq1,\\
0.0875r^{-0.15}+0.165r, & r<1,
\end{cases}\\[4pt]
\epsilon_Y &=
\frac{0.03255M_tE_{\rm eV}}
{Z_pZ_t(M_p+M_t)\sqrt{D}},\\[4pt]
\Gamma &= \frac{W}{1+(M_p/7)^3}, \notag\\[4pt]
k_e &= 0.079
\frac{(M_p+M_t)^{3/2}Z_p^{2/3}\sqrt{Z_t}}
{M_p^{3/2}\sqrt{M_t}D^{3/4}},\\[4pt]
E_{\rm th} &=
\frac{U_s}{\Lambda}
\begin{cases}
6.7, & M_p>M_t,\\
1+5.7M_p/M_t, & M_p\leq M_t.
\end{cases}
\end{align}
Here, $\Lambda=4M_pM_t/(M_p+M_t)^2$ is the maximum
fraction of kinetic energy transferred in a binary
elastic collision.
The nuclear stopping cross section obtained from the ZBL formalism is used by default, while the Thomas–Fermi cross section
is also available as an alternative. For target materials without tabulated coefficients, $Q = 1$, $W = 0.35U_s$ and $s = 2.5$ are
adopted.

Based on the intermediate-energy nuclear sputtering calculations reported in Ref. ~\cite{Mieskes},
a material-dependent empirical correction factor is introduced:
\begin{equation}
  C_h(Z_t)=0.6304(Z_t/26)^{-1.018}.
\end{equation}
This parameterization provides a continuous material-dependent correction as a function of the target atomic number.
The angular correction is of Yamamura type \cite{Angle}:
\begin{equation}
F_n(\theta;f,\theta_m)=(\cos\theta)^{-f}\exp\{f\cos\theta_m[1-1/\cos\theta]\}.
\end{equation}
For the intermediate-energy parameterization, $f_h=1.5$ and $\theta_{m,h}=85^\circ$ are adopted.
For the low-energy regime, the angular parameters were determined by fitting the SDTrimSP results
presented in Fig.~6 of Ref. \cite{Trachanas}.
\begin{table}[H]\centering
  \caption{
    Calibration parameters for low-energy ion irradiation of Cu.
    The correction factor $C_l$ scales the original Yamamura sputtering yield at normal incidence.}
\small
\begin{tabular}{lrrrr}\toprule
Ion & $E$ (keV) & $C_l$ & $f$ & $\theta_m$ (deg)\\\midrule
Ar &  2 & 1.404 & 1.960 & 66.75 \\
Ar & 36 & 0.941 & 1.273 & 83.13 \\
p  &  2 & 1.011 & 2.071 & 81.97 \\
p  &  6 & 1.071 & 2.054 & 83.74 \\
\bottomrule\end{tabular}
\end{table}
The three low-energy parameters are interpolated
linearly in $\ln E$ between the two energy points
for each ion species. Outside this energy range,
the nearest endpoint values are used.
The proton and argon parameters are combined using
a mass-dependent weighting factor

\begin{equation}
v=
\begin{cases}
0, & r_m\leq1,\\
\dfrac{\ln r_m}{\ln40}, & 1<r_m<40,\\
1, & r_m\geq40,
\end{cases}
\end{equation}
where $r_m=63.546M_p/M_t$.A smooth transition between the low- and
intermediate-energy regimes is introduced using
\begin{equation}
x=
\begin{cases}
0, & E_u\leq E_l,\\
\dfrac{\ln(E_u/E_l)}{\ln(E_h/E_l)},
& E_l<E_u<E_h,\\
1, & E_u\geq E_h,
\end{cases}
\end{equation}
where $E_l=0.006$ MeV/u and $E_h=0.4$ MeV/u are the lower and upper transition energies,
respectively. The interpolation weight is given by
\begin{equation}
w=3x^2-2x^3.
\end{equation}

The resulting parameters are obtained by linear interpolation as
\begin{equation}
P=(1-w)P_l+wP_h,
\end{equation}
where $P$ denotes $C$, $f$, or $\theta_m$, and $P_l$ and $P_h$
represent the corresponding low- and intermediate-energy parameters,
respectively.
Finally, the nuclear sputtering yield is given by
\begin{equation}
Y_n=CY_0F_n(\theta).
\end{equation}
The empirical interpolation scheme provides a continuous transition between the low- and intermediate-energy parameterizations.
Its extension to other target materials and higher energies represents an extrapolation of the calibration datasets.

\subsection{Thermal-spike sputtering}
Electronic thermal-spike sputtering is associated with energy initially deposited in the electronic subsystem of the target
material. Electron--phonon coupling transfers part of this energy to the lattice, producing transient local heating that can lead
to surface atom emission, as illustrated in Fig.~\ref{fig:sputtering-mechanisms}(b).
Nuclear stopping can also produce localized lattice heating.
In the present work, these effects are described by the semi-empirical contributions $Y_{\rm ETS}$ and $Y_{\rm NTS}$
rather than by explicitly solving the coupled energy-transport equations discussed in Ref.~\cite{Mieskes}.
The difference between the measured total sputtering yield $Y_{\rm exp}$ and the calculated nuclear sputtering yield
$Y_{\rm TC}$ reported in Ref.~\cite{Mieskes} is used to calibrate the thermal-spike model.

Empirical power-law expressions are introduced to describe the dependence of the thermal-spike contributions on nuclear
and electronic stopping powers, the electron--phonon coupling constant, and the surface binding energy, as follows:
\begin{align}
Y_{\rm NTS}&=\frac{4.85}{U_s}A(S_n/0.2)^p(g/10^{19})^h F_{\rm TS},\\
Y_{\rm ETS}&=\frac{4.85}{U_s}B(S_e/20)^q(g/10^{19})^k F_{\rm TS},\\
F_{\rm TS}&=\left(\frac{\cos72^\circ}{\cos\theta}\right)^{1.5}.
\end{align}
The stopping powers are expressed in keV/nm, $g$ in W\,m$^{-3}$\,K$^{-1}$, and $U_s$ in eV, with the
material parameters adopted from Ref.~\cite{Mieskes}.
The fitting parameters are $A=0.25567$, $B=2.54538$, $p=1.15700$, $q=1.97921$, $h=-0.27000$, and $k=1.62023$.
In the present model, thermal-spike contributions are evaluated only at projectile energies of 0.4 MeV/u and above
due to the limited availability of experimental data at lower energies. The angular dependence is described by
an empirical function based on the trend reported in Ref. \cite{Mieskes}.
At grazing incidence, the calculated thermal-spike yields should be interpreted with caution,
since ion reflection is not explicitly included in the model.

\subsection{Implementation and erosion depth}
The standalone tool implementation supports atomic-number selection, projectile isotope mass,
specified or equilibrium charge state, automatic or manual stopping powers, and manual nuclear sputtering yields
at the selected incidence angle. The second calculation stage independently accepts a sputtering yield,
incident particle rate or flux density, exposure duration, and a linked or separately selected target.
For incident rate $\dot N$ (ions/s) and actual irradiated surface area $A_s$ (cm$^2$),
\begin{equation}
\mathcal{F}=\dot N t/A_s,\qquad \Delta d=Y\mathcal{F}/n.
\end{equation}
Here $\mathcal{F}$ is cumulative fluence in ions/cm$^2$ and $\Delta d$ in cm.
The particle flux density can either be specified directly or calculated from the incident particle rate
and the irradiated surface area, depending on the available beam parameters.
The estimate assumes constant yield, uniform irradiation over the specified surface, and no redeposition or surface evolution.

During the preparation of this work, ChatGPT (OpenAI) was used to assist with the implementation of the physical models
and the development of the computational tool. The authors reviewed the results and take full responsibility for the content
of this publication.

\section{Comparison with published data}

The calculated stopping powers  and sputtering yields
are compared with published experimental and simulation
data for low- and intermediate-energy ion irradiation. The irradiation conditions are summarized in
Table~\ref{tab:published_data}. The intermediate-energy data are used for comparison
of $S_n$, $S_e$, $Y_n$, and $Y_{\rm total}$, while the low-energy data are used to examine the angular
dependence of nuclear sputtering.

\begin{table}[h]
\centering
\caption{Summary of published datasets used for comparison.}
\label{tab:published_data}
\small
\setlength{\tabcolsep}{4pt}
\begin{tabular}{ccccc}
\hline
Ion & Target & Energy & Angle & Ref. \\
\hline
Au, I & Ti, Zr, Au & 55--275 MeV & $72^\circ$
& \cite{Mieskes} \\
Ar & Cu & 2, 36 keV & 0--$70^\circ$
& \cite{Trachanas} \\
p & Cu & 2, 6 keV &  0--$70^\circ$
& \cite{Trachanas} \\
\hline
\end{tabular}
\end{table}

\begin{figure}[!t]
    \centering
    \includegraphics[width=1.05\columnwidth,height=0.21\textheight]{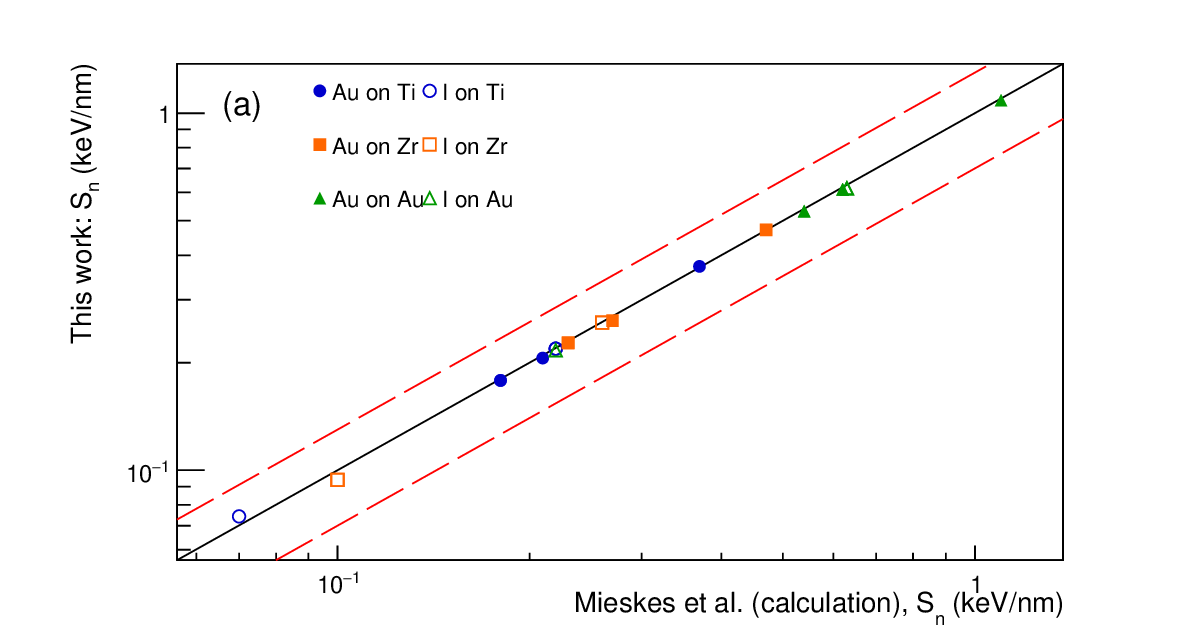}\\[-4pt]
    \includegraphics[width=1.05\columnwidth,height=0.21\textheight]{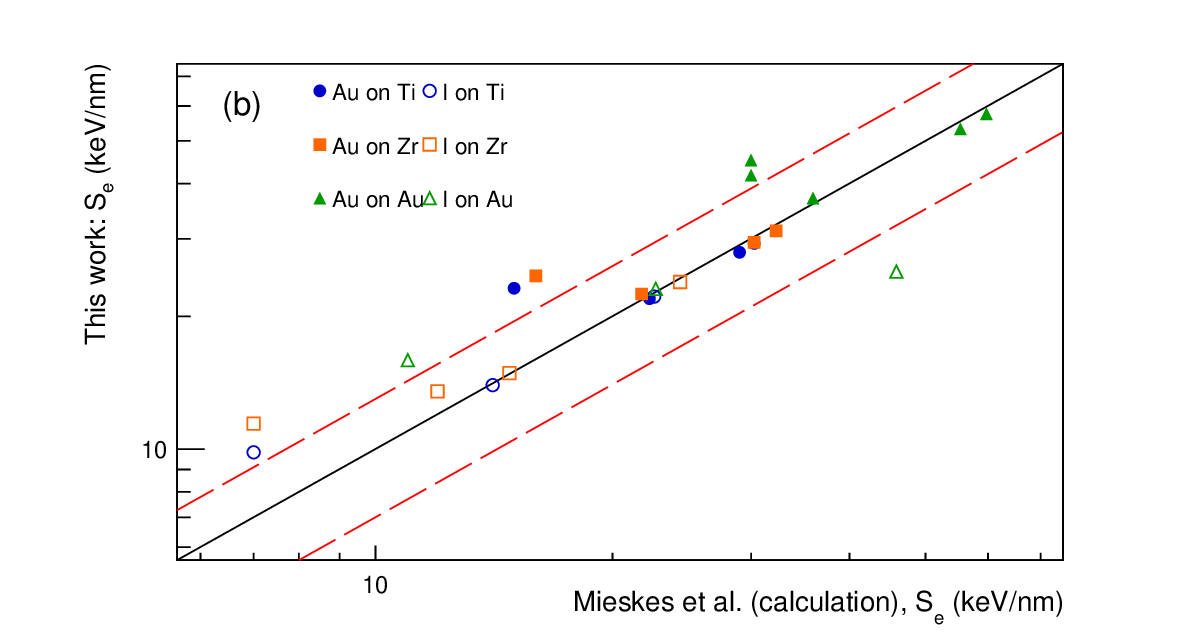}\\[-4pt]
    \includegraphics[width=1.05\columnwidth,height=0.21\textheight]{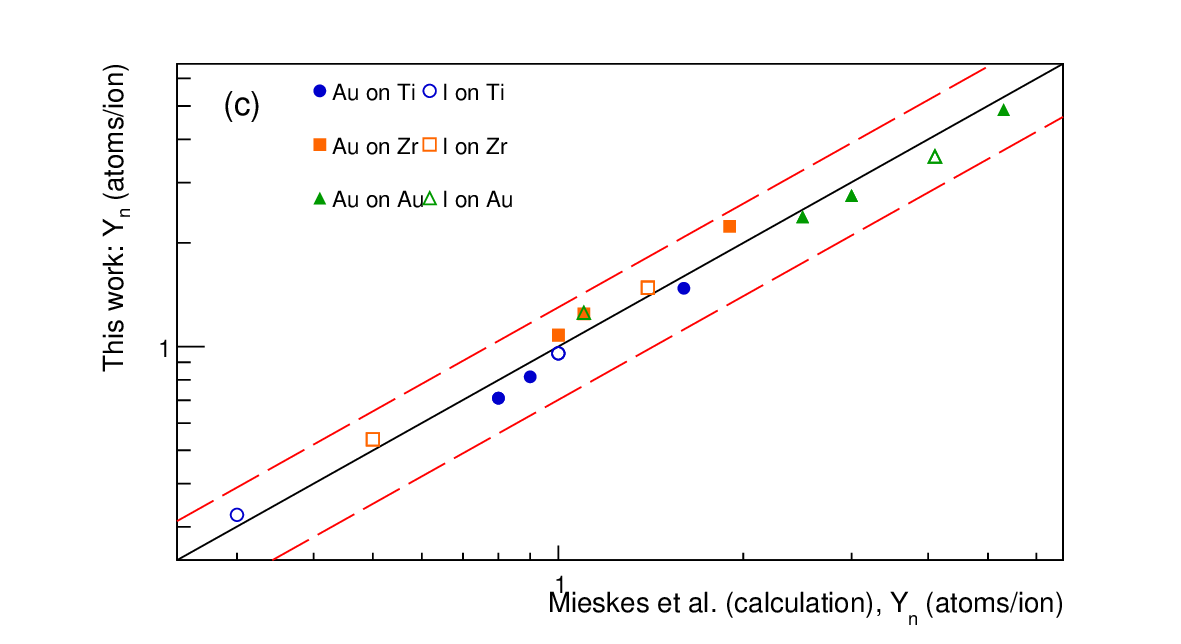}\\[-4pt]
    \includegraphics[width=1.05\columnwidth,height=0.21\textheight]{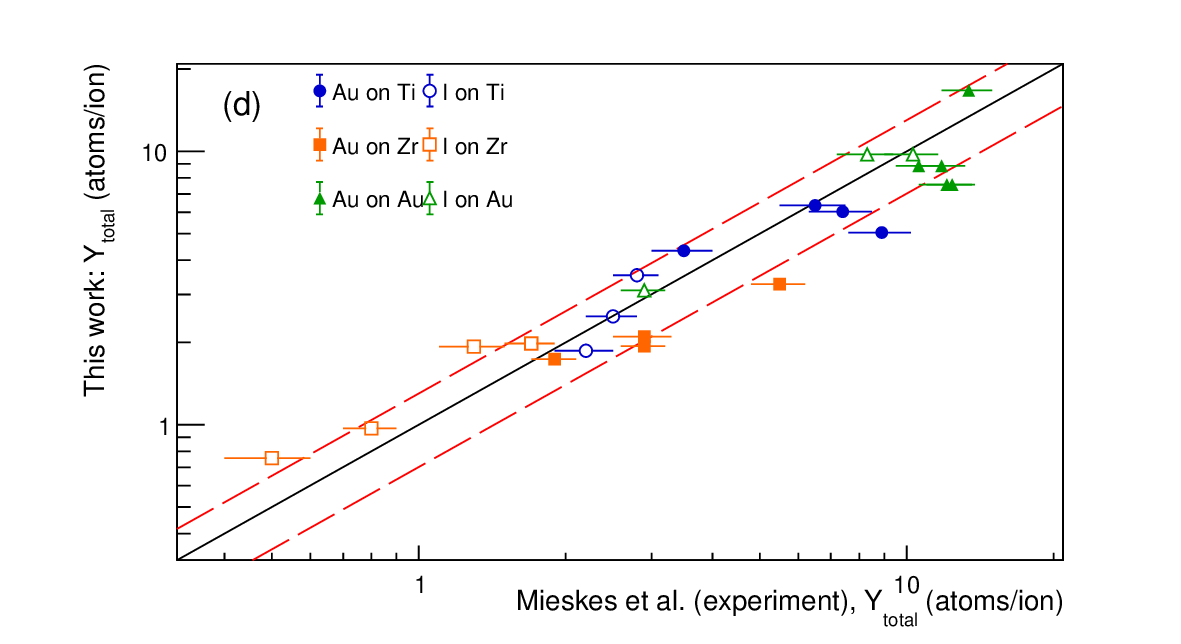}
    \caption{
      Comparison of stopping powers and sputtering yields obtained in this work with the published results from Ref.
      \cite{Mieskes}
      for Au and I ions incident on Ti, Zr, and Au targets. The panels show (a) nuclear stopping power,
      (b) electronic stopping power, (c) nuclear sputtering yield, and (d) total sputtering yield.
      Panels (a)–(c) show comparisons with published calculations,
      whereas panel (d) shows comparisons with experimental measurements.
      The solid black lines denote $y=x$, while the dashed red lines indicate relative deviations of $\pm30\%$.
      Filled and open symbols represent Au and I projectiles, respectively.
    }
    \label{fig:expt_comparison}
\end{figure}

\subsection{Intermediate-energy heavy-ion data}
The dataset reported in Ref. \cite{Mieskes} comprises 23 irradiation conditions, including both equilibrium
and specified nonequilibrium charge states. The calculated stopping powers and nuclear sputtering yields are
compared with the published numerical results, whereas the total sputtering yields are compared
with the experimental measurements.
Fig. \ref{fig:expt_comparison} a) and b) show the comparison of the nuclear and electronic stopping powers, respectively,
for Au and I ions incident on Ti, Zr, and Au targets.
The nuclear stopping powers show good agreement with the reference data, with a mean absolute relative deviation of
$\approx$ 2$\%$, while the corresponding deviation for the electronic stopping powers is $\approx$ 19$\%$.
Fig. \ref{fig:expt_comparison} c) shows the comparison of the nuclear sputtering yields, with a deviation
of $\approx$ 9$\%$. The calulated total sputtering yields are compared with the experimental measurements
in Fig. \ref{fig:expt_comparison} d), with a corresponding deviation of $\approx$ 24$\%$.
The thermal-spike contribution accounts for approximately 35–75$\%$ of the total sputtering yield,
depending on the target material.
The relatively small deviations in nuclear stopping power are consistent with the good agreement obtained
for nuclear sputtering yields. In contrast, the larger deviations in electronic stopping power can be amplified
by the nearly quadratic dependence of the electronic thermal-spike contribution on $S_e$.
The extent to which these deviations affect the total sputtering yield depends on the relative contributions
of the individual sputtering mechanisms.

\begin{figure}[!t]\centering
\includegraphics[width=1.05\columnwidth,height=0.21\textheight]{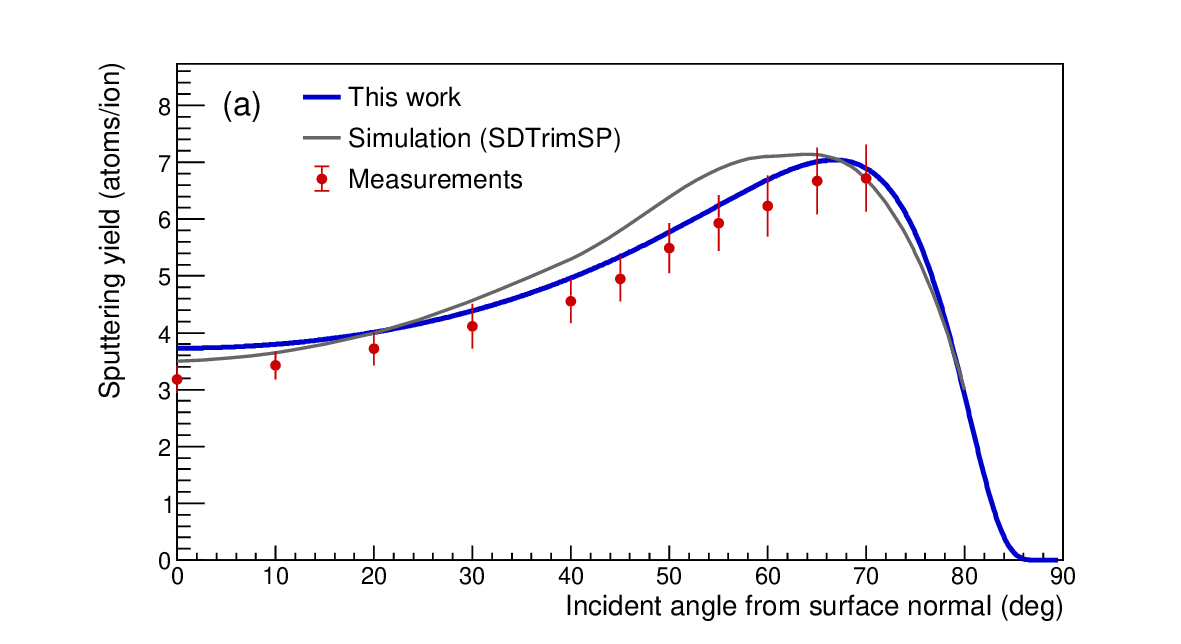}\\[-4pt]
\includegraphics[width=1.05\columnwidth,height=0.21\textheight]{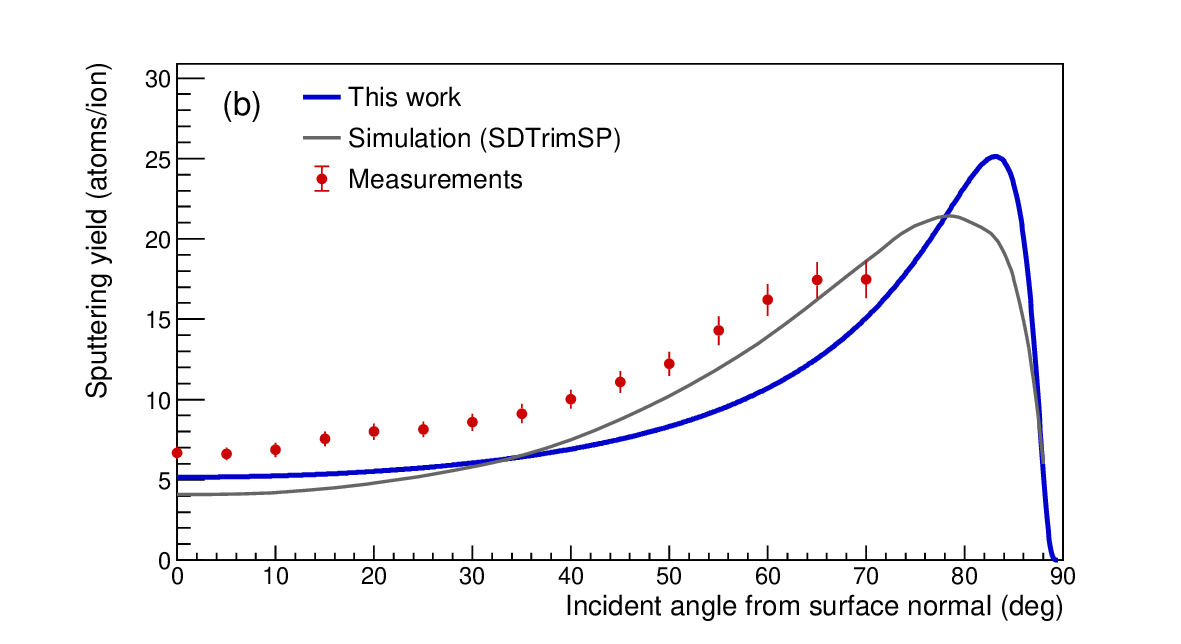}\\[-4pt]
\includegraphics[width=1.05\columnwidth,height=0.21\textheight]{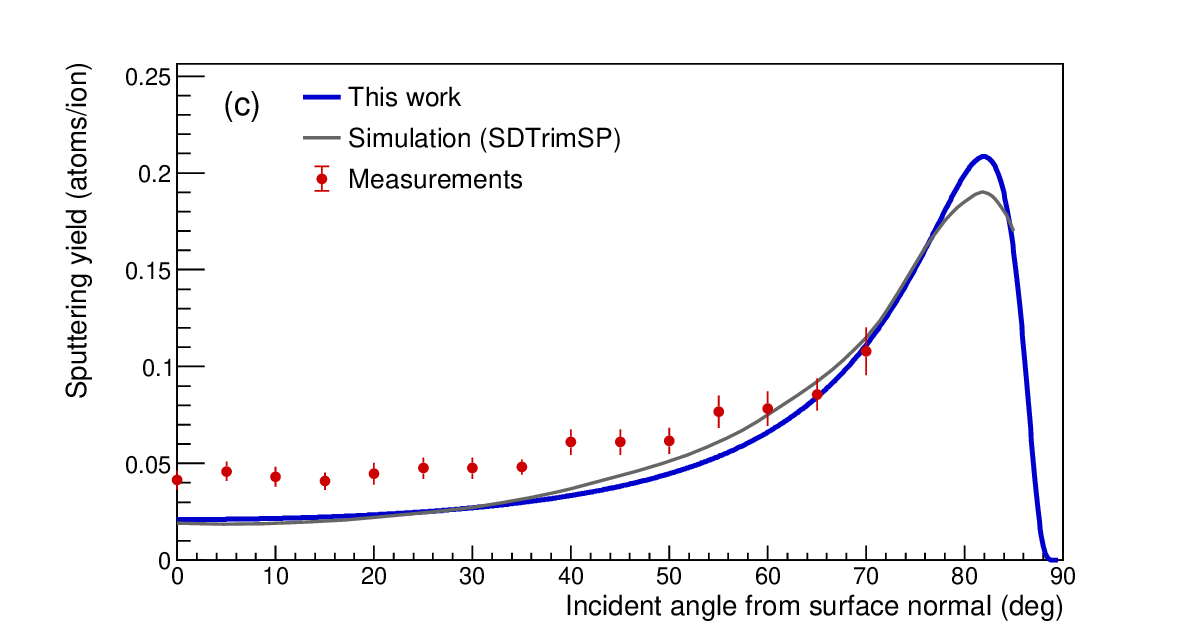}\\[-4pt]
\includegraphics[width=1.05\columnwidth,height=0.21\textheight]{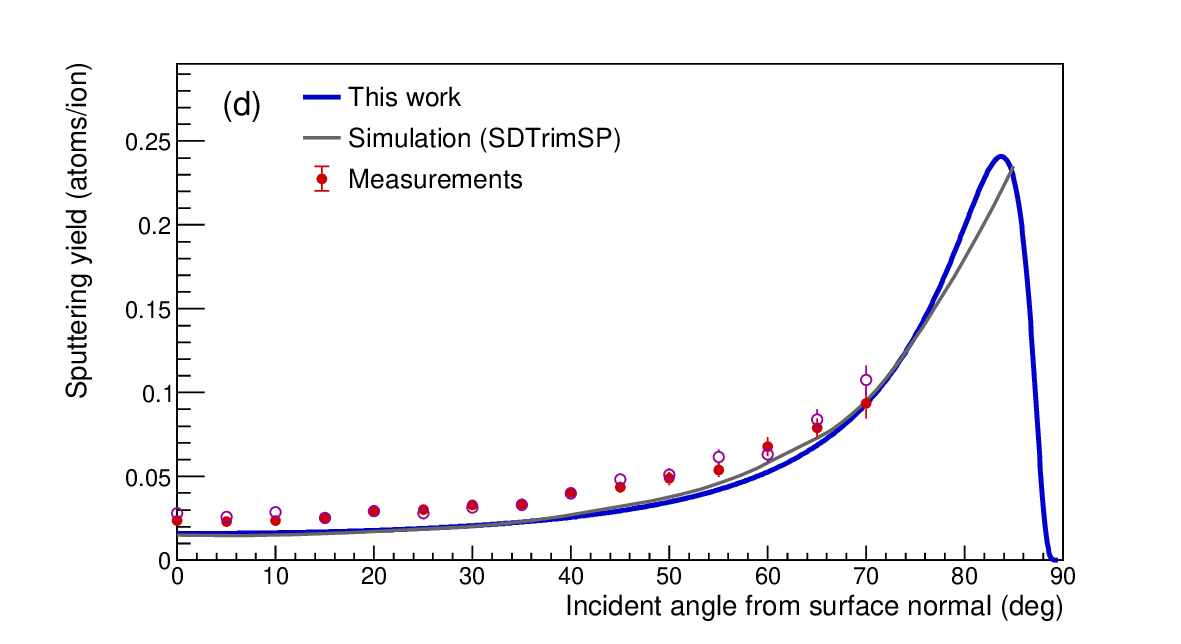}
\caption{
  Angular dependence of sputtering yields for (a) 2 keV Ar ions, (b) 36 keV Ar ions, (c) 2 keV protons,
  and (d) 6 keV protons incident on Cu targets. The blue and gray solid lines represent the present model
  and SDTrimSP simulations, respectively. Symbols with error bars represent experimental measurements.
  The simulation and experimental data, including experimental uncertainties,
  were approximately digitized from Fig. 6 of Ref. ~\cite{Trachanas}.
  In panel (d), the red and magenta symbols represent measurements with increasing and decreasing incidence angles, respectively.
}
\label{fig:angular_comparison}
\end{figure}
\subsection{Low-energy angular dependence}
The calculated angular dependence of sputtering yields for Ar and proton irradiation of Cu is compared with experimental
measurements and SDTrimSP simulations reported in Ref.~\cite{Trachanas}, as shown in
Fig.~\ref{fig:angular_comparison}. In this low-energy regime, only the nuclear sputtering
contribution is considered, consistent with the SDTrimSP calculations.
The experimental data and associated uncertainties were approximately digitized from the published figure.
The SDTrimSP simulation results were used to calibrate the low-energy nuclear sputtering model, as they cover
a wider range of incidence angles than the available experimental measurements.
Figs.~\ref{fig:angular_comparison}(a) and (b) show the angular dependence of sputtering yields for Ar ions at 2 and 36 keV,
respectively, while Figs.~\ref{fig:angular_comparison}(c) and (d) show the corresponding results for protons at 2 and 6 keV.
The calculated sputtering yields show reasonable agreement with the experimental measurements, with an overall mean
absolute relative deviation of approximately 30$\%$. The experimental yields are generally underestimated at small
incidence angles, particularly for proton irradiation.
For all four irradiation conditions, the calculated sputtering yields increase with incidence angle, reach a maximum, and then
decrease rapidly toward grazing incidence. The incidence angle corresponding to the maximum sputtering
yield varies with the projectile species and energy. Since the experimental data are limited to incidence angles
up to $70^\circ$, further measurements at larger incidence angles are needed to assess the predicted maximum yields
and their angular positions.

\section{Conclusions and Discussion}

A unified semi-empirical model incorporating both nuclear and electronic sputtering contributions has been developed
to estimate sputtering yields and material erosion depths. The calculated results for low- and intermediate-energy ion beams
show good agreement with published simulations and experimental measurements, with mean absolute relative deviations
within 30$\%$ for the datasets considered.
The implementation of the model as a standalone computational tool provides a practical and efficient means of predicting
beam-induced material erosion and assessing the service lifetimes of accelerator components exposed to energetic ion beams.

The present results demonstrate the applicability of the model in the low- and intermediate-energy regimes,
extending up to approximately 1 MeV/u. The extension of the present model to higher energies,
particularly in the range of tens to hundreds of MeV/u, requires further evaluation of the nuclear
and electronic stopping powers.
Further experimental investigations of stopping powers and sputtering yields over a wider range of projectile species,
target materials, incident energies, and incidence angles are needed to assess and refine the present model.
Such measurements would provide a basis for improving the semi-empirical sputtering parameterization
and extending its applicability, particularly in the high-energy and grazing-incidence regimes.


\section*{Acknowledgments}
This material is based upon work supported by the U.S. Department of Energy, Office of Science,
Office of Nuclear Physics and used resources of the Facility for Rare Isotope Beams (FRIB) Operations,
which is a DOE Office of Science User Facility under Award Number DE-SC0023633.


\end{document}